\documentclass[10pt,twocolumn,letterpaper]{article}
\usepackage[margin=0.65in,columnsep=0.25in]{geometry}
\usepackage[T1]{fontenc}
\usepackage{lmodern,microtype}
\usepackage{amsmath,amssymb,amsfonts,mathtools,amsthm}
\usepackage{graphicx,cite,url,booktabs,tikz}
\usepackage{algorithm,algpseudocode}
\usepackage[hidelinks]{hyperref}
\renewcommand{\thesection}{\Roman{section}}

\newtheorem{lemma}{Lemma}
\newtheorem{proposition}{Proposition}
\newtheorem{theorem}{Theorem}

\newenvironment{keywords}{\par\noindent\textbf{Keywords: }}{\par}
\date{}
\begin{document}
\title{\fontsize{18}{22}\selectfont Optimal GPU Placement for Collective Communication\\over Reconfigurable Optical Networks}
\author{Jiaheng Xiong and Qiaolun Zhang}
\maketitle
\begin{abstract}
Optical circuit switches (OCSs) provide high-bandwidth inter-server connectivity for GPU clusters, but their reconfiguration can introduce substantial waiting during collective communication. We observe that such waiting depends not only on the amount of optical traffic but also on its temporal distribution across communication rounds. This observation motivates TempoRank, which minimizes collective completion time through GPU placement without modifying the original collective algorithm. By analyzing optical port reuse, we derive a general lower bound on reconfiguration waiting, establish conditions for its attainment, and characterize when reconfiguration can be fully hidden. Exploiting the combinatorial structures of classical collective algorithms, we derive exact reductions of the GPU placement problem and obtain globally optimal constructions that generate the complete GPU placement in linear time. We further establish scaling laws for optical resource requirements, showing that optimal GPU placement can reduce the number of required OCSs by 60\% in a representative configuration while attaining the transfer lower bound, neglecting fixed communication latency. Numerical evaluations demonstrate a speedup of up to $1.63\times$ over the fastest evaluated baseline.
\end{abstract}


\section{Introduction}
\label{sec:introduction}

\begin{figure*}[!t]
\centering
\resizebox{0.96\textwidth}{!}{\input{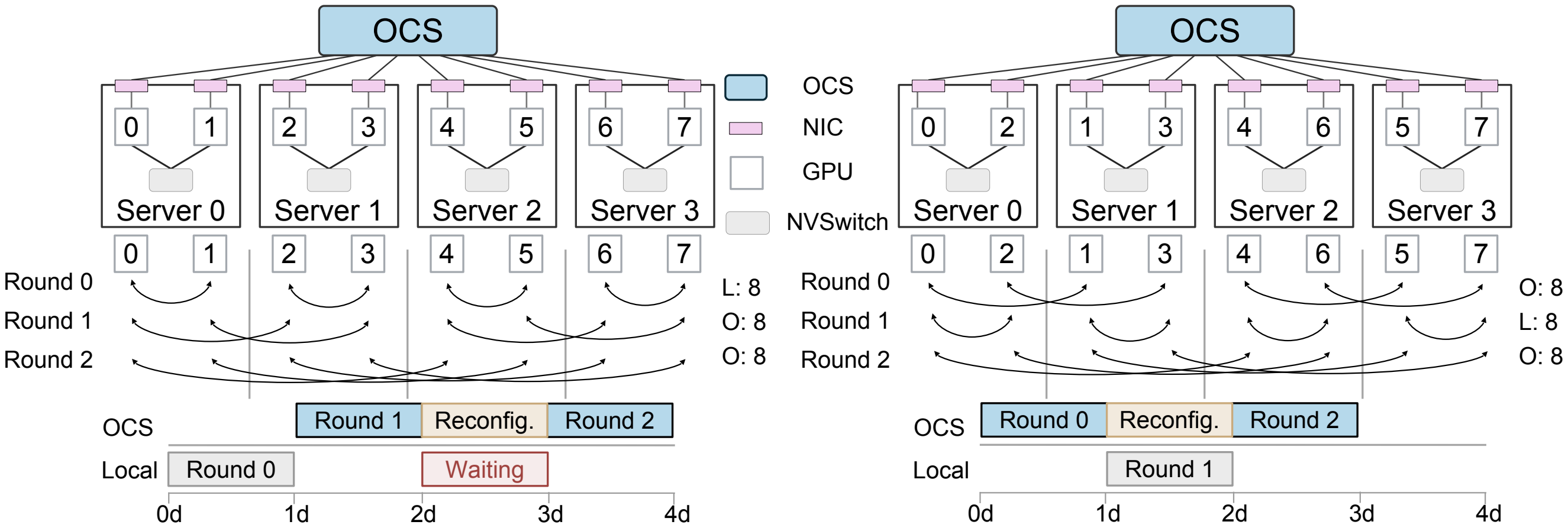}}
\caption{Recursive Doubling AllReduce on eight GPUs, four two-GPU servers, and one OCS. Left: contiguous GPU placement, which assigns consecutively indexed GPUs to the same server ($\mathrm L\mathrm O\mathrm O$). Right: TempoRank placement ($\mathrm O\mathrm L\mathrm O$). \(\mathrm L\) and \(\mathrm O\) denote local and optical rounds, respectively; L:8 and O:8 indicate eight directed transfers of the corresponding type. Each transfer carries the same amount of data; both placements have 16 optical transfers and generate the same optical traffic. With round duration $d$, reconfiguration time $R=d$, and the first optical configuration preinstalled, completion falls from $4d$ to $3d$.}
\label{fig:temporal-motivation}
\end{figure*}

Distributed GPU computing relies on collective communication to exchange data across GPUs~\cite{NVIDIAOverview,Wang2023TopoOpt}. In modern GPU clusters, GPUs within a server exchange data through high-bandwidth local interconnects, whereas optical circuit switches (OCSs), coupled with advances in silicon photonics, can provide inter-server connectivity at comparable bandwidths~\cite{Khani2021SiPML}. Collective algorithms typically organize data exchanges into successive rounds, with GPUs communicating with different partners in each round. Reconfigurable optical networks can adapt their connectivity to the communication demands of successive rounds. However, changing optical connections requires non-negligible reconfiguration time, during which the affected ports are unavailable for communication. Recent work, such as SWOT~\cite{Wu2026SWOT}, addresses this problem by overlapping communication and optical reconfiguration. While one set of optical ports serves the current communication round, other ports can be reconfigured in preparation for subsequent rounds.

We observe that demands for optical circuits can concentrate in a few consecutive communication rounds, requiring optical ports to serve new partners before reconfiguration completes, while leaving these ports idle in other rounds. Such concentration arises from the interaction between the communication structure of a collective and the placement of GPUs across servers. Consider Recursive Doubling AllReduce on eight GPUs distributed across four two-GPU servers and connected through a single OCS, as illustrated in Fig.~\ref{fig:temporal-motivation} (left). Each communication round takes time $d$, reconfiguration takes time $R=d$, and the first required optical configuration is preinstalled. GPU 0 communicates with GPUs 1, 2, and 4 in successive rounds. Under this placement, the first exchange is local, whereas the next two require optical circuits. The same communication pattern arises at every GPU. The OCS remains idle during the first round, but all NIC optical ports are occupied during the second. The third round immediately needs these ports to connect to different GPUs and must therefore wait for the full reconfiguration time $R$. The collective stalls even though a single OCS can serve all transfers in either optical round.

Dispersing concentrated optical demands across collective rounds provides more time for the OCS to reconfigure its ports before they are needed again. The order of communication rounds is fixed, but whether a transfer uses a local interconnect or an optical circuit depends on whether its source and destination GPUs are placed on the same server. In Fig.~\ref{fig:temporal-motivation} (right), placing GPUs 0 and 2, rather than 0 and 1, in the same server makes GPU 0's second-round exchange local and its first-round exchange optical. Extending this placement across all servers makes the first and third rounds optical and the second round local. The local round, which previously preceded both optical rounds, now overlaps with reconfiguration, allowing the optical connections required by the final round to become available in time. Both placements generate the same optical traffic, use the same network resources, and perform one optical reconfiguration during execution, yet collective completion time decreases from $4d$ to $3d$.

This example suggests that collective completion time can be reduced by changing when, rather than how much, communication traverses the optical network. Since all rounds share a single GPU placement, making one round local may cause previously local transfers in other rounds to traverse the optical network. Which rounds can remain local is therefore constrained by the communication structure of the collective. Even when these rounds can be freely selected, their optimal positions depend on the amount of data exchanged in each round and the time available for optical reconfiguration. Moreover, with multiple OCSs, communication through one OCS can provide time for others to reconfigure. The large number of possible GPU placements makes direct enumeration impractical. We instead exploit the communication structure of each collective to derive optimal placements.

We summarize our main contributions as follows:

\begin{itemize}
\item We reveal the temporal concentration of optical demands as a fundamental cause of reconfiguration waiting in collective communication. We establish a theoretical framework that relates the temporal distribution of optical demands to the availability of optical resources, providing a mathematical characterization of reconfiguration waiting and revealing when it can be fully hidden.
\item We exploit the combinatorial structures of classical collective algorithms to derive exact reductions of the GPU placement problem. These reductions yield closed-form placements for Recursive Doubling and Binary Bruck, and a dynamic programming algorithm for Rabenseifner ReduceScatter and mirrored AllReduce. All three constructions achieve global optimality and generate the complete GPU placement in linear time.
\item We translate these theoretical results into optical network design principles. TempoRank achieves a speedup of up to $1.63\times$ over the fastest evaluated baseline. Our analysis establishes scaling laws for optical resource requirements and shows that optimal GPU placement can reduce the number of required OCSs by 60\% in representative configurations while attaining the transfer lower bound.
\end{itemize}

\section{Model and Problem Definition}
\label{sec:model}

\subsection{Optical GPU Network}

\begin{figure}[!t]
\centering
\resizebox{\columnwidth}{!}{\input{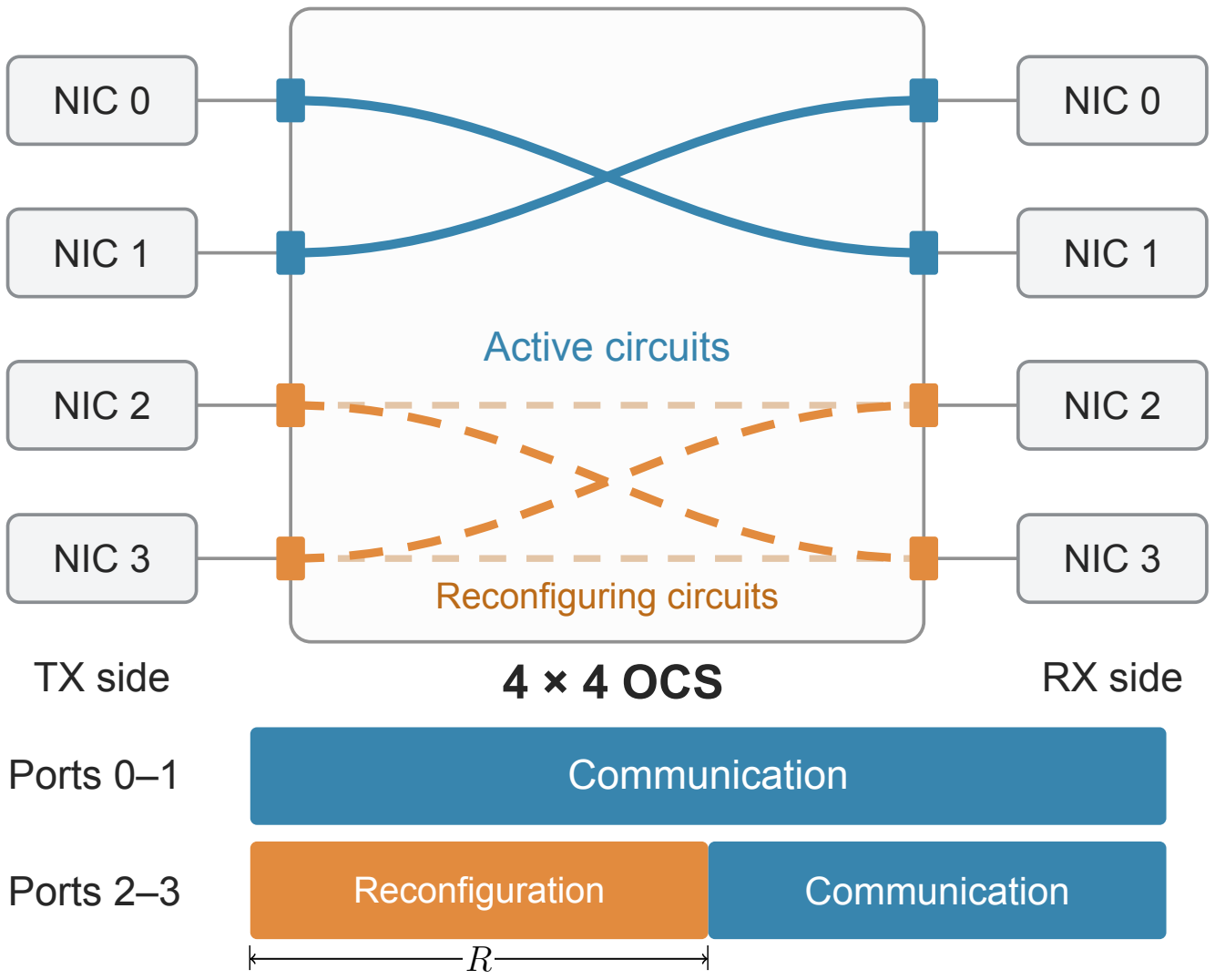}}
\caption{Optical circuit connectivity and independent-port reconfiguration. In the illustrated $4\times4$ OCS, ports 0--1 remain active while ports 2--3 reconfigure for time $R$ and then resume communication.}
\label{fig:ocs-port-reuse}
\end{figure}

We consider a GPU cluster as illustrated in Fig.~\ref{fig:temporal-motivation}, consisting of $P$ GPUs distributed across $S$ servers, with $s=P/S$ GPUs per server. GPUs within a server communicate through an NVSwitch, while each GPU is connected to a dedicated network interface card (NIC) for inter-server communication. The optical network consists of $N\ge1$ parallel OCSs, with each NIC providing a transmit/receive (TX/RX) port pair for each OCS. As illustrated in Fig.~\ref{fig:ocs-port-reuse}, each OCS is modeled as a $P\times P$ nonblocking switch, capable of establishing up to $P$ simultaneous directed circuits through arbitrary one-to-one connections between its input and output ports. In particular, a single OCS can simultaneously serve any one-to-one communication pattern in which each GPU sends to one destination and receives from one source. Each OCS in our model represents a nonblocking switching resource that may be implemented using one or more physical optical switches. We consider single-hop communication, where each inter-server transfer uses a direct optical circuit between its source and destination NICs, without intermediate forwarding or traffic splitting.

An optical transfer occupies its circuit and the corresponding TX and RX ports throughout the communication round. After a transfer completes, its optical ports can be reused for subsequent transfers. Reusing a port to communicate with a different GPU requires an uninterrupted reconfiguration time $R\ge0$. During this interval, the affected TX ports cannot transmit and the affected RX ports cannot receive. We allow independent-port reconfiguration, in which optical ports can be reconfigured independently and concurrently. Reconfiguration can therefore overlap with communication within a server or through other available optical ports.

\subsection{Collective Communication Model}

We consider a collective consisting of $\ell$ communication rounds, indexed by $i=0,\ldots,\ell-1$. A collective may consist of multiple stages, each comprising a sequence of communication rounds, such as the ReduceScatter and AllGather stages of Rabenseifner AllReduce. GPUs are indexed from $0$ to $P-1$, and servers from $0$ to $S-1$. In each round $i$, every GPU sends data to one destination and receives data from one source. The resulting communication pattern is described by a permutation $f_i$, where $f_i(r)$ denotes the destination of GPU $r$. Transfers within a server are local transfers, whereas transfers between servers are optical transfers under our network model. Each round must complete at all GPUs before the next round can begin, imposing a global barrier between consecutive rounds. Let $d_i>0$ denote the time required to execute round $i$ when all its optical circuits are available, excluding waiting for reconfiguration. Round durations are fixed independently of GPU placement and optical scheduling. This holds when both local and optical transfers are limited by the same GPU input/output rate rather than by network contention, and their fixed communication latencies are equal or negligible.

We describe a GPU placement by $\pi$, with $\pi(r)$ denoting the server hosting GPU $r$. The placement remains fixed throughout collective execution. The optical demands in round $i$ are therefore given by
\begin{equation}
\mathcal D_i(\pi)=\{(r,f_i(r)):0\le r<P,\ \pi(r)\ne\pi(f_i(r))\}.
\label{eq:physical-optical-demands}
\end{equation}
A communication round may contain both local and optical transfers. For the two placements in Fig.~\ref{fig:temporal-motivation}, the numbers of required optical circuits in successive rounds are $(0,8,8)$ and $(8,0,8)$, respectively, showing how placement changes optical demands.

To accommodate these demands, an optical schedule $\sigma$ specifies the OCS assigned to each optical transfer and the timing of communication and reconfiguration. A feasible schedule respects the collective's round order, round durations, global barriers, and optical resource constraints. GPU placement and initial optical configurations can be freely chosen subject to the network constraints and are established before execution. Their setup time is excluded from collective completion time.

\subsection{Problem Formulation}

When all required optical circuits are available in time, the collective can execute its rounds consecutively without waiting. The resulting total communication time $G=\sum_{i=0}^{\ell-1}d_i$ is the completion time without waiting and a common lower bound across all GPU placements and feasible schedules. We refer to $G$ as the transfer lower bound. Under GPU placement $\pi$ and a feasible optical schedule $\sigma$, the collective completion time is
\begin{equation}
T(\pi,\sigma)=G+W(\pi,\sigma),
\label{eq:transfer-lower-bound}
\end{equation}
where $W(\pi,\sigma)\ge0$ is the total time spent waiting for required optical circuits throughout the collective.

Since $G$ is fixed, we seek a GPU placement and a feasible optical schedule that minimize waiting time:
\begin{equation}
T^\star=\min_{\pi,\sigma}T(\pi,\sigma),
\label{eq:joint-objective}
\end{equation}
where $\pi$ ranges over all GPU placements with $s$ GPUs per server, and $\sigma$ ranges over all feasible schedules for the chosen placement.

\begin{figure*}[!t]
\centering
\includegraphics[width=0.95\textwidth]{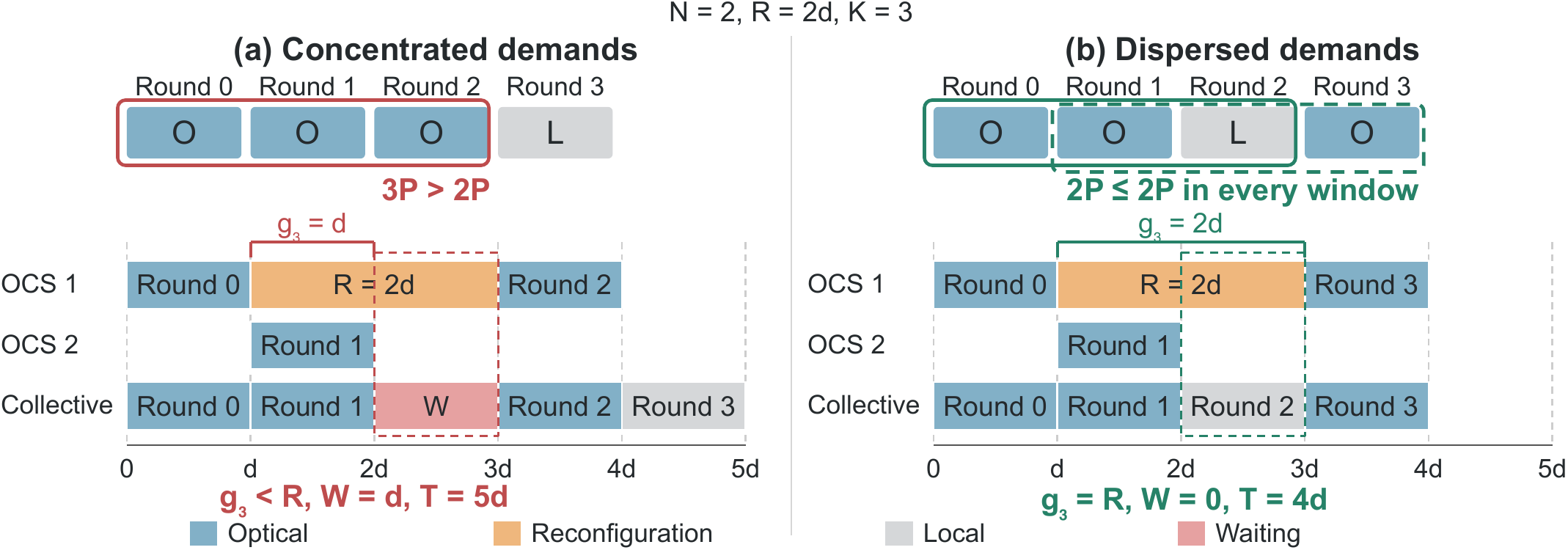}
\caption{Temporal concentration of optical demands and waiting time. Both placements have four equal-duration rounds, three optical and one local, with $N=2$ and $R=2d$. \(\mathrm O\) and \(\mathrm L\) denote optical and local rounds, respectively, and the three-round window corresponds to $K=3$ in Section~\ref{sec:zero-wait}. Here, $g_3$ denotes the communication time available before the third optical round reuses an OCS.}
\label{fig:temporal_reuse}
\end{figure*}

\section{Fundamental Theory of GPU Placement}
\label{sec:fundamental}

Under our network model, round durations are independent of GPU placement, so the placement problem reduces to minimizing reconfiguration waiting. We begin by analyzing the timing constraints imposed by optical port reuse at a single GPU.

\subsection{Fundamental Bounds on Optical Port Reuse}
\label{sec:port-reuse-bounds}

Because collective rounds are separated by global barriers, waiting at any GPU delays the entire collective. Analyzing a single GPU therefore provides a lower bound on collective completion time. Consider a GPU and any selected sequence of its optical transfers in rounds $i_1<\cdots<i_n$, with a different destination for each selected transfer. The sequence need not include all optical transfers of this GPU. Let $W_t$ denote the total waiting time through the completion of round $i_t$, with $W_0=0$. We analyze a collective, or an individual stage of a multistage collective, with $\ell$ rounds and transfer lower bound $G$. Since each GPU's NIC provides only $N$ optical transmit ports, serving more than $N$ distinct destinations inevitably requires port reuse and reconfiguration. For $t>N$, we define the reuse gap as the total duration of the communication rounds strictly between rounds $i_{t-N}$ and $i_t$:
\begin{equation}
g_t=\sum_{i=i_{t-N}+1}^{i_t-1}d_i.
\label{eq:port-reuse-gap}
\end{equation}
The reuse gap excludes waiting. The transfers in rounds $i_{t-N}$ and $i_t$ need not use the same port under an arbitrary schedule. In Fig.~\ref{fig:temporal_reuse}, the third optical transfer occurs in Round 2 on the left and Round 3 on the right, giving $g_3=d$ and $g_3=2d$, respectively.

\begin{lemma}[Optical port reuse bound]
\label{lem:port-reuse}
For any GPU placement and feasible optical schedule, $W_t\geq W_{t-1}$ for $1\leq t\leq n$, and
\begin{equation}
W_t\geq
\max\{W_{t-1},W_{t-N}+R-g_t\},
\qquad N<t\leq n.
\label{eq:reuse-lower-bound}
\end{equation}
\end{lemma}

\begin{proof}
By the pigeonhole principle, among the $N+1$ optical transfers $t-N,\ldots,t$, at least two must use the same transmit port. Since their destinations are distinct, the interval between these two transfers must accommodate reconfiguration. Since the rounds follow a fixed order, this reconfiguration period lies between the completion of round $i_{t-N}$ and the start of round $i_t$. This interval consists of $g_t$ units of communication time and $W_t-W_{t-N}$ units of waiting. Hence, $g_t+W_t-W_{t-N}\geq R$. Together with the monotonicity of waiting time, this proves the inequality.
\end{proof}

\subsection{Exact Characterization of Waiting Time}
\label{sec:exact-delay}

A round is called local if all its transfers are local, and optical if all its transfers are optical. Since every GPU sends to one destination and receives from one source, a single nonblocking OCS can serve an entire optical round. When a GPU placement produces only local and optical rounds, assigning successive optical rounds to OCSs in cyclic order allows all GPUs to share the same reconfiguration schedule. This structure enables the simultaneous attainment of the bound in Lemma~\ref{lem:port-reuse} under the following conditions.

\begin{proposition}[Exact waiting time for local and optical rounds]
\label{prop:optimal-cyclic}
Suppose that every communication round is either entirely local or entirely optical, with distinct outgoing destinations across optical rounds. Let $i_1<\cdots<i_{n}$ enumerate all optical rounds, and let $\widehat W_t$ denote the minimum cumulative waiting time through the completion of round $i_t$. Then
\begin{equation}
\widehat W_t=
\max\{\widehat W_{t-1},
\widehat W_{t-N}+R-g_t\},
\qquad N<t\leq n,
\label{eq:waiting-recurrence}
\end{equation}
with $\widehat W_t=0$ for $0\leq t\leq\min\{N,n\}$.
\end{proposition}

\begin{proof}
Assign successive optical rounds cyclically to the $N$ OCSs, configuring each OCS for its first use before collective execution and initiating subsequent reconfiguration immediately after its current transfer completes. The first $N$ optical rounds, if present, incur no waiting. Thereafter, optical round $i_t$ reuses the OCS previously used in round $i_{t-N}$. The intervening communication and waiting provide $g_t+\widehat W_{t-1}-\widehat W_{t-N}$ units of time for reconfiguration. Executing each round as early as possible therefore yields the stated recurrence. By induction, Lemma~\ref{lem:port-reuse} implies $W_t\geq\widehat W_t$ for every feasible schedule. The cyclic OCS assignment attains these values simultaneously across all GPUs, and any remaining local rounds incur no additional waiting. The minimum stage completion time is therefore $G+\widehat W_{n}$.
\end{proof}

\subsection{Necessary and Sufficient Conditions for Zero Waiting}
\label{sec:zero-wait}

Dispersing optical demands enlarges the reuse gaps, as illustrated in Fig.~\ref{fig:temporal_reuse}, where placing the local round within the reuse gap eliminates waiting without increasing the number of OCSs. The recurrence in Proposition~\ref{prop:optimal-cyclic} characterizes when this is possible.

\begin{proposition}[Zero-wait characterization]
\label{prop:zero-wait}
For a placement satisfying the conditions of Proposition~\ref{prop:optimal-cyclic}, reconfiguration can be fully hidden if and only if $g_t\geq R$ for every $N<t\leq n$.
\end{proposition}

\begin{proof}
The recurrence in Proposition~\ref{prop:optimal-cyclic} remains zero if every reuse gap covers $R$. Conversely, a violated inequality introduces positive waiting, which cannot decrease thereafter.
\end{proof}

For a nonempty stage with equal round durations $d$, the reuse gap becomes $g_t=(i_t-i_{t-N}-1)d$. Consequently, Proposition~\ref{prop:zero-wait} requires $i_t-i_{t-N}\geq K$, where the sliding-window length is $K=\lceil R/d\rceil+1$. Equivalently, every window of $K$ consecutive rounds, truncated at the stage boundary, contains at most $N$ optical rounds. Since each optical round requires $P$ directed circuits and the optical demand sets of different optical rounds are disjoint, zero waiting is equivalent to
\begin{equation}
\max_{0\leq z<\ell}
\left|
\bigcup_{i=z}^{\min(z+K-1,\ell-1)}
\mathcal D_i(\pi)
\right|
\leq NP.
\label{eq:zero-wait-demand-window}
\end{equation}
Thus, whether reconfiguration can be fully hidden depends on the concentration of optical demands within a window of rounds, rather than their total number alone. Figure~\ref{fig:temporal_reuse} illustrates this condition: both placements require $3P$ optical circuits in total, but only $\mathrm O\mathrm O\mathrm L\mathrm O$ keeps the demand within $2P$ circuits in every three-round window and therefore eliminates waiting.

When round durations differ, a fixed number of rounds no longer corresponds to a fixed amount of reconfiguration time. We therefore express the same condition in continuous time. Let $\tau_i=\sum_{z=0}^{i-1}d_z$ denote the start of round $i$ in an execution without waiting. After serving optical round $i$, an OCS needs an additional time $R$ before it can serve another optical round with different communication partners. We therefore associate each optical round with a reservation interval $I_i=[\tau_i,\tau_i+d_i+R)$. The extension by $R$ represents the time required before the OCS can be reused. Zero waiting is equivalent to
\begin{equation}
\max_{\tau\in\mathbb R}
\sum_{i:\mathcal D_i(\pi)\neq\emptyset}
\mathbf 1\{\tau\in I_i\}
\leq N.
\label{eq:zero-wait-interval-overlap}
\end{equation}
Here, the indicator function $\mathbf 1\{\cdot\}$ equals one if its condition holds and zero otherwise. By the classical interval partitioning result~\cite{Kleinberg2006AlgorithmDesign}, the maximum overlap of the reservation intervals equals the minimum number of OCSs required to accommodate them, with each optical round assigned to a single OCS. Since the reservation intervals are ordered by their starting and ending times, more than $N$ intervals overlap precisely when $\tau_{i_t}<\tau_{i_{t-N}}+d_{i_{t-N}}+R$ for some $t>N$, which is equivalent to $g_t<R$. The sliding-window condition for equal round durations is therefore a special case of~\eqref{eq:zero-wait-interval-overlap}.

\subsection{Optimality of GPU Placement}
\label{sec:placement-optimality}

The recurrence in~\eqref{eq:waiting-recurrence} provides a lower bound on waiting for any selected sequence of optical transfers at a GPU with distinct destinations. To obtain a lower bound that holds across all GPU placements, we must identify optical transfers that cannot be avoided by changing the placement. Consider a communication stage in which each GPU sends to a different destination in every round. Even when a number of optical transfers is unavoidable at some GPU, their round indices may differ across placements. Let $\mathcal Q$ be a nonempty family of increasing sequences of round indices. For each $Q\in\mathcal Q$, let $\widehat W(Q)=\widehat W_{|Q|}$ denote the cumulative waiting-time bound obtained from~\eqref{eq:waiting-recurrence}, using the original round durations. Whenever a round set is supplied, its elements are evaluated in increasing order. We set $\widehat W(\emptyset)=0$.

\begin{theorem}[GPU placement optimality]
\label{thm:placement-optimality}
Suppose that for every GPU placement, there is a GPU whose rounds requiring optical transfers contain a sequence $Q\in\mathcal Q$ as a subsequence. The optimal stage completion time then satisfies
\begin{equation}
T^\star\geq
G+\min_{Q\in\mathcal Q}\widehat W(Q).
\label{eq:placement-lower-bound}
\end{equation}
Equality holds if a minimizing sequence can be realized as the sequence of optical rounds shared by all GPUs by a placement satisfying the conditions of Proposition~\ref{prop:optimal-cyclic}.
\end{theorem}

\begin{proof}
For any GPU placement and feasible optical schedule, select a GPU whose rounds requiring optical transfers contain a sequence $Q\in\mathcal Q$. By Lemma~\ref{lem:port-reuse} and the waiting-time recurrence,
\[
T(\pi,\sigma)
\geq G+\widehat W(Q)
\geq G+\min_{Q'\in\mathcal Q}\widehat W(Q').
\]
If a minimizing sequence is realized at every GPU by a placement satisfying Proposition~\ref{prop:optimal-cyclic}, the corresponding completion time equals the lower bound. Hence, the placement is globally optimal.
\end{proof}

\section{Optimal GPU Placement Constructions}
\label{sec:constructions}

We now use the bounds in Section~\ref{sec:fundamental} to construct optimal GPU placements for three classical collective algorithms. Throughout this section, we consider $P=2^k$ GPUs with $s=2^h$ GPUs per server, where $0\leq h\leq k$, and $N\geq1$ parallel OCSs. Let $q=k-h$, so that the number of servers is $S=P/s=2^q$. Each single-stage collective studied here has $k$ communication rounds.

\subsection{Recursive Doubling AllReduce}
\label{sec:xor-locality}
\label{sec:recursive-doubling}

In Recursive Doubling, GPU $r$ exchanges data with GPU $r\oplus2^i$ in round $i$, where $\oplus$ denotes bitwise XOR. Each GPU exchanges the same amount of data in every round. Since each round flips a single bit of the GPU index, any $h$ selected rounds can be made local by grouping GPUs whose indices differ only at the corresponding bit positions. Each group contains exactly $2^h=s$ GPUs, while flipping any of the remaining $q$ bits changes the server and therefore requires an optical transfer.

Let $J$ denote the selected set of $h$ local rounds, and let $i_1<\cdots<i_q$ denote the bit positions outside $J$. Since round $i$ flips bit $i$, these positions are also the optical round indices used in Section~\ref{sec:fundamental}. Under this grouping rule, GPU $r$ is assigned to server
\begin{equation}
\pi(r)=\sum_{t=1}^{q}2^{t-1}
\left(\left\lfloor\frac{r}{2^{i_t}}\right\rfloor\bmod2\right).
\label{eq:coordinate-placement}
\end{equation}
We call this grouping rule coordinate placement and denote its implementation by $\operatorname{CoordinatePlacement}(P,s,J)$. Connecting GPUs whose indices differ in exactly one bit gives a binary hypercube. By the edge-isoperimetric inequality for the hypercube~\cite{Hart1976Cube}, any set of $s=2^h$ vertices induces at most $sh/2$ edges. Thus, the average number of local communication partners per GPU in a server is at most $h$, so at least one GPU has at most $h$ local partners and requires at least $q$ optical transfers. Coordinate placement realizes any selection of $h$ local rounds simultaneously at all GPUs and attains the corresponding port reuse bound by Proposition~\ref{prop:optimal-cyclic}. Theorem~\ref{thm:placement-optimality} therefore reduces the original placement problem exactly to selecting the $h$ rounds that remain local at every GPU.

The remaining question is where these local rounds should be placed to provide the most time for optical reconfiguration. Under the cyclic OCS assignment of Proposition~\ref{prop:optimal-cyclic}, every $N$ successive optical rounds use all $N$ OCSs exactly once. For $q>N$, we partition the optical rounds from the end of the collective into $w=\lfloor(q-1)/N\rfloor$ complete optical groups of $N$ rounds, indexed by $j=1,\ldots,w$, leaving an initial group of $m=q-wN$ rounds, indexed by $j=0$. The initial group uses preconfigured OCSs, whereas each subsequent group contains optical rounds that require OCS reuse. Placing $x_j$ consecutive local rounds before each complete group provides additional time for multiple OCSs to reconfigure concurrently, giving the pattern
\begin{equation}
\mathrm O^m(\mathrm L^{x_1}\mathrm O^N)\cdots(\mathrm L^{x_w}\mathrm O^N),
\label{eq:rd-word}
\end{equation}
where $\mathrm O$ and $\mathrm L$ denote optical and local rounds, respectively, and the counts $x_j\geq0$ of preceding local rounds satisfy $\sum_{j=1}^{w}x_j=h$. Appendix~\ref{app:optimality} establishes that, for equal or nonincreasing round durations, restricting the search to patterns of this form preserves global optimality.

With equal round durations $d$, each reuse gap associated with complete optical group $j$, $1\leq j\leq w$, contains $N-1$ optical rounds and $x_j$ local rounds, providing $(N-1+x_j)d$ units of reconfiguration time. Since waiting at one OCS also allows others to reconfigure, Proposition~\ref{prop:optimal-cyclic} gives an additional waiting of $[R-(N-1+x_j)d]^+$ for the group, where $[x]^+=\max\{x,0\}$. The quantity $[R-g_t]^+$ measures the reconfiguration time not covered by communication within the reuse gap. It need not equal the additional waiting at round $i_t$, since waiting within the same gap also provides time for reconfiguration. The group waiting time is nonincreasing and discretely convex in $x_j$: each additional local round reduces waiting by $d$, or by the remaining waiting time if it is smaller than $d$. By a standard exchange argument, if two optical groups differ by at least two in their numbers of preceding local rounds, moving one local round to the group with fewer cannot increase total waiting. Algorithm~\ref{alg:rd} therefore distributes the local rounds as evenly as possible across the complete optical groups.

\begin{algorithm}[!htbp]
\caption{GPU Placement for Recursive Doubling}
\label{alg:rd}
\footnotesize
\algrenewcommand\algorithmicrequire{\textbf{Input:}}
\algrenewcommand\algorithmicensure{\textbf{Output:}}
\begin{algorithmic}[1]
\Require GPU count $P$, GPUs per server $s$, number of OCSs $N$
\Ensure Optimal GPU placement $\pi$
\State $k\gets\log_2P$, $h\gets\log_2s$, $q\gets k-h$
\If{$q\leq N$} \label{line:rd-no-reuse}
    \State $J\gets\{0,\ldots,h-1\}$ \Comment{empty if $h=0$} \label{line:rd-initial-local}
\Else
    \State $w\gets\lfloor(q-1)/N\rfloor$, $m\gets q-wN$ \label{line:rd-group-count}
    \State $u\gets\lfloor h/w\rfloor$, $v\gets h\bmod w$ \label{line:rd-allocation}
    \State $x_j\gets u+\mathbf{1}\{j\leq v\}$ for $1\leq j\leq w$ \label{line:rd-block-lengths}
    \State $J\gets$ zero-based local positions in~\eqref{eq:rd-word} \label{line:rd-local-positions}
\EndIf
\State Group GPUs by matching index bits outside $J$ \label{line:rd-group-gpus}
\State Assign each group to its server using~\eqref{eq:coordinate-placement} \label{line:rd-server-assignment}
\State \Return $\pi$
\end{algorithmic}
\end{algorithm}

Algorithm~\ref{alg:rd} computes $k,h,q$ (Line~1) and selects $h$ local rounds if no OCS reuse is required (Lines~\ref{line:rd-no-reuse}--\ref{line:rd-initial-local}). Otherwise, Line~\ref{line:rd-group-count} determines the group structure in~\eqref{eq:rd-word}, and Lines~\ref{line:rd-allocation}--\ref{line:rd-block-lengths} distribute the local rounds as evenly as possible across the complete groups. Line~\ref{line:rd-local-positions} records their positions in $J$. Lines~\ref{line:rd-group-gpus}--\ref{line:rd-server-assignment} implement $\operatorname{CoordinatePlacement}$ using~\eqref{eq:coordinate-placement}, and Line~12 returns the resulting placement.

\begin{theorem}[Optimal GPU placement for Recursive Doubling]
\label{thm:rd}
For the equal-duration XOR communication pattern described above, Algorithm~\ref{alg:rd} returns a globally optimal GPU placement. For $q\leq N$, the minimum completion time is $G=kd$. Otherwise,
\begin{equation}
\begin{aligned}
T_{\mathrm{RD}}^{\star}
={}&kd+(w-v)[R-(N-1+u)d]^+\\
&+v[R-(N+u)d]^+.
\end{aligned}
\label{eq:rd-optimum}
\end{equation}
where $u=\lfloor h/w\rfloor$ and $v=h\bmod w$.
\end{theorem}

Equation~\eqref{eq:rd-optimum} follows by summing the group waiting times and adding $kd$; Appendix~\ref{app:optimality} proves optimality. The placement depends only on $P$, $s$, and $N$, regardless of $d$ and $R$.

\subsection{Rabenseifner ReduceScatter and AllReduce}
\label{sec:reducescatter}

Rabenseifner ReduceScatter shares the same XOR communication pattern as Recursive Doubling, so the GPU placement problem again reduces to selecting which rounds remain local. The difference lies in the amount of data exchanged in each round. Starting with $M$ bytes per GPU, each GPU transmits $M/2^{i+1}$ bytes in round $i$, reducing the received data with the half it retains. Under a common transfer rate and latency, the round durations satisfy $d_0\geq\cdots\geq d_{k-1}>0$. Earlier local rounds therefore provide more reconfiguration time than later ones, so distributing the local rounds evenly across optical groups need not minimize waiting.

\begin{figure}[t]
\centering
\includegraphics[width=\columnwidth]{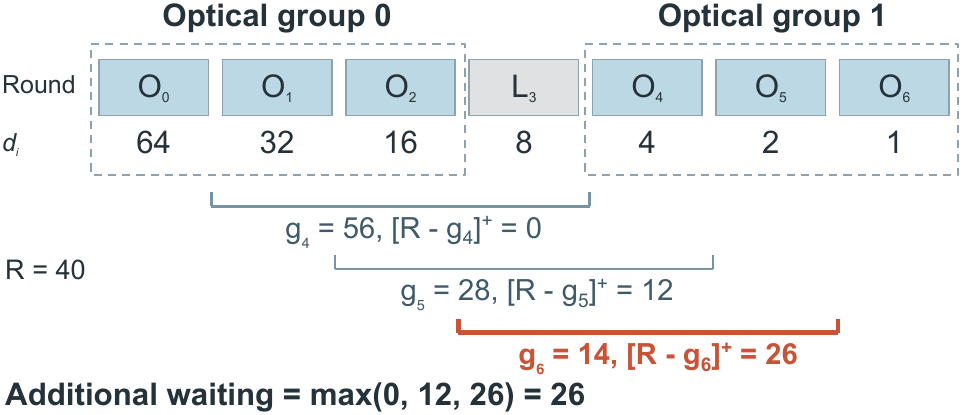}
\caption{Overlapping reuse gaps under decreasing round durations with $N=3$ and $R=40$. The subscripts of $\mathrm O$ and $\mathrm L$ denote round indices starting from zero, whereas $t$ in $g_t$ counts optical rounds only, starting from one. The last reuse gap has the largest $[R-g_t]^+$ and determines the additional waiting of the optical group.}
\label{fig:group_waiting}
\end{figure}

Consider the grouped pattern in~\eqref{eq:rd-word}. Within each complete optical group, all reuse gaps contain the same number of intervening rounds and share the preceding local rounds. Under nonincreasing round durations, later reuse gaps are no larger than earlier ones. Since waiting also provides time for concurrent reconfiguration, Proposition~\ref{prop:optimal-cyclic} implies that the additional waiting of the group equals the largest value of $[R-g_t]^+$ within that group, attained at its last optical round, as illustrated in Fig.~\ref{fig:group_waiting}.

For $q>N$, let $b_j$ denote the final round of optical group $j$, with $b_0=m-1$ and $b_w=k-1$. Under cyclic OCS assignment, rounds $b_{j-1}$ and $b_j$ use the same OCS. There are $x_j=b_j-b_{j-1}-N$ local rounds before group $j$, and the reuse gap associated with the last optical round of group $j$ contains all rounds strictly between these two boundaries. Minimizing total waiting therefore amounts to
\begin{equation}
\min_{\substack{
b_0=m-1,\ b_w=k-1\\
b_j-b_{j-1}\geq N}}
\sum_{j=1}^{w}
\left[
R-\sum_{i=b_{j-1}+1}^{b_j-1}d_i
\right]^+.
\label{eq:rs-weighted-optimum}
\end{equation}
\begin{algorithm}[!htbp]
\caption{GPU Placement for Rabenseifner}
\label{alg:rs}
\footnotesize
\algrenewcommand\algorithmicrequire{\textbf{Input:}}
\algrenewcommand\algorithmicensure{\textbf{Output:}}
\begin{algorithmic}[1]
\Require GPU count $P$, GPUs per server $s$, number of OCSs $N$, reconfiguration time $R$, and nonincreasing positive round durations $(d_0,\ldots,d_{k-1})$, where $k=\log_2P$
\Ensure Optimal GPU placement $\pi$
\State $k\gets\log_2P$, $h\gets\log_2s$, $q\gets k-h$
\If{$q\leq N$} \label{line:rs-no-reuse}
    \State $J\gets\{0,\ldots,h-1\}$ \Comment{empty if $h=0$} \label{line:rs-initial-local}
\Else
    \State $w\gets\lfloor(q-1)/N\rfloor$, $m\gets q-wN$ \label{line:rs-group-count}
    \State $F_0(m-1)\gets0$; all other initial states $\gets\infty$ \label{line:rs-initialization}
    \State Evaluate~\eqref{eq:rs-dp} on feasible states; record predecessors \label{line:rs-recurrence}
    \State Recover $b_0,\ldots,b_w$ by traceback from $F_w(k-1)$ \label{line:rs-traceback}
    \State $J\gets\bigcup_{j=1}^{w}\{b_{j-1}+1,\ldots,b_j-N\}$ \label{line:rs-local-positions}
\EndIf
\State \Return $\Call{CoordinatePlacement}{P,s,J}$ \label{line:rs-group-gpus}
\end{algorithmic}
\end{algorithm}

Since each summand depends only on two consecutive group boundaries, the problem exhibits optimal substructure and can be solved by dynamic programming. Algorithm~\ref{alg:rs} follows Algorithm~\ref{alg:rd} in Lines~1--5, but optimizes the local-round positions through the recurrence below when $q>N$. The initial optical group ends at $m-1$ and uses preconfigured OCSs, so its waiting is $F_0(m-1)=0$; all other initial states are infeasible (Line~\ref{line:rs-initialization}). Let $F_j(b)$ denote the minimum cumulative waiting time through optical group $j$, ending at round $b$. For $1\leq j\leq w$, its feasible ending rounds satisfy $m-1+jN\leq b\leq m-1+jN+h$. If the preceding optical group ends at round $a$, the reuse gap is $\tau_b-\tau_{a+1}$, using the round start times defined in Section~\ref{sec:zero-wait}. Line~\ref{line:rs-recurrence} therefore evaluates the recurrence
\begin{equation}
F_j(b)=
\min_{a\leq b-N}
\left\{
F_{j-1}(a)+[R+\tau_{a+1}-\tau_b]^+
\right\},
\label{eq:rs-dp}
\end{equation}
Line~\ref{line:rs-traceback} recovers the optimal group boundaries by backtracking from $F_w(k-1)$. Line~\ref{line:rs-local-positions} collects the local rounds preceding each group into $J$, and Line~\ref{line:rs-group-gpus} returns the coordinate placement defined in~\eqref{eq:coordinate-placement}.

\begin{theorem}[Optimal GPU placement for Rabenseifner]
\label{thm:rs-weighted}
For the single-stage XOR communication pattern described above with nonincreasing positive round durations, Algorithm~\ref{alg:rs} returns a globally optimal GPU placement. Its minimum completion time is $G$ for $q\leq N$, and otherwise
\begin{equation}
T_{\mathrm{RS}}^\star=G+F_w(k-1).
\label{eq:rs-completion-time}
\end{equation}
\end{theorem}

\begin{proof}
Appendix~\ref{app:optimality} proves that the grouped construction attains the global lower bound.
\end{proof}

\label{sec:mirrored-allreduce}
We consider Rabenseifner AllReduce in which ReduceScatter is followed by an AllGather stage that visits the same communication partners in reverse order, with the corresponding rounds exchanging the same amount of data. We refer to this execution as mirrored Rabenseifner AllReduce. Under identical transfer-rate and latency parameters, the two stages have identical minimum completion times when optimized independently. In the optimal ReduceScatter schedule constructed above, each OCS retains its configuration after its final optical round. These retained configurations allow AllGather to follow the reversed ReduceScatter schedule without additional waiting at the stage boundary. The combined execution therefore attains the sum of the individual stage optima, yielding $T_{\mathrm{AR}}^\star=2T_{\mathrm{RS}}^\star$.

\subsection{Binary Bruck All-to-All}
\label{sec:bruck}

Unlike Recursive Doubling and Rabenseifner, Binary Bruck does not allow arbitrary selection of local rounds. It consists of $k$ rounds, with GPU $r$ sending data to GPU $(r+2^i)\bmod P$ in round $i$. The amount of data transmitted by each GPU is identical across rounds. For $q>0$, we first show that under any GPU placement, every server contains at least one GPU that requires optical transfers in all of the first $q$ rounds. Suppose that every GPU within a server sends to at least one GPU on the same server during these rounds. The resulting directed communication graph has minimum out-degree at least one and therefore contains a directed cycle of length at most $s$. Each edge on this cycle advances the GPU index by a positive offset no greater than $2^{q-1}$, modulo $P$. The total advance along the cycle is therefore positive and at most $s2^{q-1}=P/2$, yet must be a multiple of $P$, which is impossible. Hence, every server contains at least one GPU whose first $q$ outgoing transfers are all optical.

This unavoidable concentration of optical demands suggests a natural construction: make precisely the first $q$ rounds optical at every GPU while keeping all subsequent rounds local. Since $S=2^q$, the first $q$ communication offsets change the remainder of the GPU index modulo $S$, whereas the remaining offsets preserve it. Grouping GPUs with identical remainders therefore realizes the desired communication pattern, yielding the placement in Algorithm~\ref{alg:bruck}.

\begin{algorithm}[!htbp]
\caption{GPU Placement for Binary Bruck}
\label{alg:bruck}
\footnotesize
\algrenewcommand\algorithmicrequire{\textbf{Input:}}
\algrenewcommand\algorithmicensure{\textbf{Output:}}
\begin{algorithmic}[1]
\Require GPU count $P$, GPUs per server $s$
\Ensure Optimal GPU placement $\pi$
\State $S\gets P/s$ \label{line:bruck-count}
\For{$r=0,\ldots,P-1$} \label{line:bruck-loop}
    \State $\pi(r)\gets r\bmod S$
\EndFor \label{line:bruck-loop-end}
\State \Return $\pi$
\end{algorithmic}
\end{algorithm}

Algorithm~\ref{alg:bruck} computes the number of servers (Line~\ref{line:bruck-count}) and assigns GPU $r$ to server $r\bmod S$ (Lines~\ref{line:bruck-loop}--\ref{line:bruck-loop-end}). Thus, server $p$ contains GPUs $p,p+S,\ldots,p+(s-1)S$.

\begin{theorem}[Optimal GPU placement for Binary Bruck]
\label{thm:bruck}
For arbitrary positive round durations, Algorithm~\ref{alg:bruck} returns a globally optimal Binary Bruck placement. Its minimum completion time is $G+\widehat W_q$, where $\widehat W_q$ is obtained by evaluating~\eqref{eq:waiting-recurrence} on rounds $(0,\ldots,q-1)$. For equal round durations $d$ and $q>0$,
\begin{equation}
T_{\mathrm B}^{\star}
=kd+
\left\lfloor\frac{q-1}{N}\right\rfloor
[R-(N-1)d]^+,
\label{eq:bruck-optimum}
\end{equation}
For $q=0$, the optimum is $G$.
\end{theorem}

\begin{proof}
Algorithm~\ref{alg:bruck} realizes exactly the unavoidable first $q$ optical transfers at every GPU, so global optimality follows from Theorem~\ref{thm:placement-optimality}. For equal round durations, $g_t=(N-1)d$ whenever $t>N$. Substituting into the recurrence of Proposition~\ref{prop:optimal-cyclic} gives
\[
\widehat W_t=\left\lfloor\frac{t-1}{N}\right\rfloor[R-(N-1)d]^+,
\qquad 1\leq t\leq q.
\]
Evaluating at $t=q$ and adding $kd$ yields~\eqref{eq:bruck-optimum}. For $q=0$, all rounds are local.
\end{proof}

The resulting Binary Bruck placement depends only on $P$ and $s$, independently of the round durations, number of OCSs, and reconfiguration time.

\subsection{Computational Complexity}
\label{sec:construction-complexity}

Algorithm~\ref{alg:rd} determines the local-round set $J$ in $\mathcal O(k)$ time. For Algorithm~\ref{alg:rs} with $q>N$, each of the $w$ complete optical groups has at most $h+1$ feasible ending rounds, and each corresponding dynamic programming state has at most $h+1$ feasible predecessors. Precomputing the round start times $\tau_i$ enables each candidate transition in~\eqref{eq:rs-dp} to be evaluated in constant time. Determining $J$, including preprocessing and traceback, therefore takes $\mathcal O(k+w(h+1)^2)$ time, which is at most $\mathcal O(\log^3P)$. For $q\leq N$, determining $J$ takes $\mathcal O(k)$ time.

Algorithms~\ref{alg:rd} and~\ref{alg:rs} generate the complete placement in $\mathcal O(P)$ time by precomputing the GPU-index bits determined by server indices and those determined by within-server GPU indices, as detailed in Appendix~\ref{app:optimality}. Algorithm~\ref{alg:bruck} requires one modulo operation per GPU. Assuming GPU indices fit in a machine word and arithmetic operations and comparisons on waiting-time values take constant time, all three algorithms take $\Theta(P)$ time, since $\log^3P=o(P)$. This matches the cost of explicitly outputting the placement of $P$ GPUs.

\section{Implications for Optical Network Design}
\label{sec:implications}

The constructions in Section~\ref{sec:constructions} minimize collective completion time for a given number of OCSs. We now ask how many OCSs optimal GPU placement can save while attaining the transfer lower bound. Let $N_{\mathrm{con}}$ and $N_{\min}$ denote the minimum numbers of OCSs required to attain the transfer lower bound under contiguous and optimal GPU placements, respectively. The ratio of the required numbers of OCSs is $N_{\mathrm{con}}/N_{\min}$, and the fraction of OCSs saved is $1-N_{\min}/N_{\mathrm{con}}$.

For Recursive Doubling and Rabenseifner, contiguous GPU placement and our constructions have the same number of optical rounds. Optimal GPU placement reduces the required number of OCSs by changing when these rounds occur. Binary Bruck exhibits a different mechanism. For $q>0$ and equal round durations, contiguous GPU placement requires $\min\{k,K\}$ OCSs, whereas the optimal placement requires only $\min\{q,K\}$. This reduction comes from decreasing the maximum number of rounds in which an individual GPU requires optical transfers. Table~\ref{tab:resource_savings} gives the exact maximum ratios and fractions of OCSs saved over $R\geq0$, neglecting fixed communication latency. The proofs are given in Appendix~\ref{app:optimality}. For example, in a cluster of 1024 GPUs with eight GPUs per server, Table~\ref{tab:resource_savings} yields maximum OCS savings of 42.9\%, 60\%, and 30\% for Recursive Doubling, Rabenseifner, and Binary Bruck, respectively. For Rabenseifner, optimal GPU placement reduces the required number of OCSs from five to two while attaining the transfer lower bound.

\begin{table}[t]
\centering
\caption{Maximum Savings in the Number of OCSs.}
\label{tab:resource_savings}
\footnotesize
\setlength{\tabcolsep}{2pt}
\renewcommand{\arraystretch}{1.35}
\begin{tabular}{@{}lccc@{}}
\toprule
Collective & Max. ratio & Max. saving & \shortstack{Sufficient\\condition} \\
\midrule
\shortstack[l]{Recursive\\Doubling} & $1+\frac{h}{\lceil q/2\rceil}$ & $\frac{h}{h+\lceil q/2\rceil}$ & $R=(\lceil q/2\rceil+h-1)d$ \\
Rabenseifner & $1+\frac{h}{2}$ & $\frac{h}{h+2}$ & $1-2^{-h}<\frac{R}{d_{q-2}}\leq1$ \\
Bruck & $1+\frac{h}{q}$ & $\frac{h}{k}$ & $R>(k-2)d$ \\
\bottomrule
\end{tabular}
\par\smallskip
\parbox{\columnwidth}{\footnotesize Exact maxima over $R\geq0$, for $q\geq\max\{2h,h+2\}$, neglecting fixed communication latency. The last column gives sufficient conditions on $R$ for attaining these maxima. Bruck and Recursive Doubling have equal round durations $d$; Rabenseifner has $d_i=d_0/2^i$. Rabenseifner denotes ReduceScatter and mirrored AllReduce. For $h=0$, all placements have identical OCS requirements and the maximum savings are zero for any $R\geq0$.}
\end{table}

For fixed $s$ and $P\to\infty$, Rabenseifner retains a maximum fractional OCS saving of $h/(h+2)$, whereas the corresponding savings for Recursive Doubling and Binary Bruck approach zero. The difference arises from the decreasing round durations of Rabenseifner: under contiguous placement, its shortest optical rounds occur consecutively, whereas GPU placement can move optical communication to earlier, longer rounds. When the total number of GPUs grows according to $P=s^3$, with $s\to\infty$, the maximum fractions of OCSs saved approach $1/2$, $1$, and $1/3$ for Recursive Doubling, Rabenseifner, and Binary Bruck, respectively. For fixed $s>1$ and $d_0$, attaining the Rabenseifner maximum as the cluster grows requires $R$ to scale with $d_{q-2}$. With fixed $R>0$, $d_0$, and $s$, its fractional saving instead tends to zero.

The constructions in Section~\ref{sec:constructions} assign each optical round to a single OCS and leave that OCS unused during reconfiguration. They can therefore be implemented using whole-OCS reconfiguration, in which the entire switch is unavailable during reconfiguration. Since Lemma~\ref{lem:port-reuse} holds even when individual ports can be reconfigured independently, both reconfiguration mechanisms attain the same optimal completion time for the studied collectives when their reconfiguration times are equal.

\section{Numerical Evaluation}
\label{sec:evaluation}

We numerically evaluate the proposed placements across different message sizes and reconfiguration times, comparing them with methods using direct optical circuits and multihop forwarding.

\begin{figure*}[!t]
\centering
\includegraphics[width=0.95\textwidth]{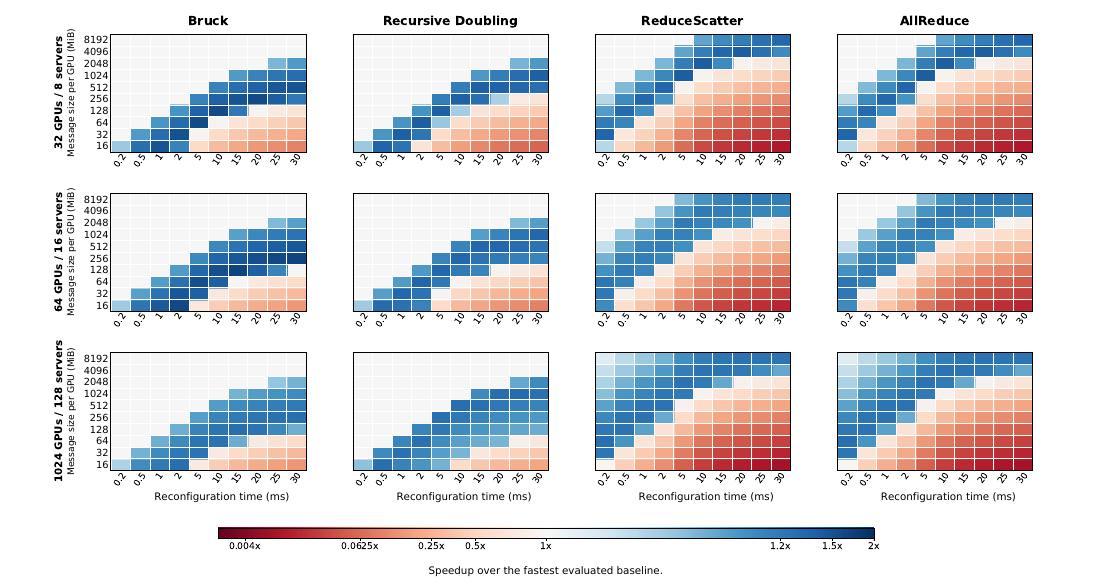}
\caption{TempoRank speedup over the fastest of SWOT, Strawman-ICR, and Harvest. Rows show 32, 64, and 1024 GPUs; columns show the four collectives. The vertical axis is message size and the horizontal axis is OCS reconfiguration time. Blue denotes a shorter completion time for TempoRank, red a longer time, and white a tie. The color scale is nonlinear to distinguish small performance differences.}
\label{fig:results-overview}
\end{figure*}

\subsection{Methodology}

We evaluate four fixed sequences of collective communication rounds on 32, 64, and 1024 GPUs: Binary Bruck All-to-All (Bruck in the figures), Recursive Doubling AllReduce (Recursive Doubling), Rabenseifner ReduceScatter (ReduceScatter), and mirrored Rabenseifner AllReduce (AllReduce). The 32- and 64-GPU systems contain four GPUs per server; the 1024-GPU system contains eight. All completion-time comparisons use two OCSs. Each GPU can inject data into the optical network at an aggregate rate of at most 100~GB/s across all its optical ports. Each optical circuit and local NVSwitch transfer is modeled at 100~GB/s. A fixed communication latency of 0.02~ms is added to each round. The time required to establish the initial OCS configurations is excluded from the completion time of every compared method.

Message size is defined differently for the evaluated collectives. For Bruck and Recursive Doubling it is the per-round, per-GPU volume. For Rabenseifner it is each GPU's initial input volume $M$; each GPU sends $M/2^{i+1}$ bytes in ReduceScatter round $i$, starting from $i=0$, and the subsequent AllGather uses the same message sizes in reverse order. For example, a 512~MiB input to Rabenseifner corresponds to a 256~MiB transfer per GPU in the first ReduceScatter round.

TempoRank is compared with SWOT~\cite{Wu2026SWOT} using contiguous GPU placement, Strawman-ICR, and multihop Harvest~\cite{Rahman2026Harvest} under the common resources above. For each collective, all methods execute the same sequence of communication rounds. Figure~\ref{fig:results-overview} summarizes speedup relative to the fastest evaluated baseline. Detailed completion-time and speedup curves for all three cluster sizes are provided in Appendix~\ref{app:additional-results}. In those plots, each speedup curve is baseline completion time divided by TempoRank completion time; values above one favor TempoRank.

\subsection{Impact of Message Size and Reconfiguration Time}

Figure~\ref{fig:results-overview} summarizes the performance of TempoRank across different message sizes, reconfiguration times, and cluster scales. TempoRank achieves a speedup of up to $1.63\times$ over the fastest evaluated baseline, attained by Binary Bruck on 64 GPUs with 256~MiB/GPU and $R=30$~ms.

Figures~\ref{fig:message-1024}, \ref{fig:message-32}, and~\ref{fig:message-64} in Appendix~\ref{app:additional-results} show the impact of message size across the three cluster scales. At $R=1$~ms, TempoRank achieves maximum speedups of $1.46\times$, $3.16\times$, and $2.25\times$ over SWOT, Strawman-ICR, and Harvest, respectively. As reconfiguration time increases, the regions of performance improvement in Fig.~\ref{fig:results-overview} shift toward larger message sizes. This behavior follows from Proposition~\ref{prop:zero-wait}: reconfiguration waiting depends on the relationship between reconfiguration time and the communication intervals available for optical port reuse. TempoRank enlarges these intervals for Recursive Doubling and Rabenseifner, allowing the transfer lower bound to be attained over a wider range of message sizes. Harvest can perform better for small messages or long reconfiguration times, as multihop forwarding over existing optical circuits can avoid costly reconfigurations. When communication intervals are sufficiently long, both TempoRank and SWOT can attain the transfer lower bound.

Figures~\ref{fig:reconfiguration-1024}, \ref{fig:reconfiguration-32}, and~\ref{fig:reconfiguration-64} show the impact of OCS reconfiguration time. Across these sweeps, TempoRank achieves maximum speedups of $1.67\times$, $3.82\times$, and $2.26\times$ over SWOT, Strawman-ICR, and Harvest, respectively. The improvements arise from two distinct mechanisms. For Binary Bruck, optimal GPU placement reduces the maximum number of optical transfers per GPU, thereby reducing the sensitivity of collective completion time to reconfiguration time. For Recursive Doubling and Rabenseifner, GPU placement extends the communication intervals available for reconfiguration without reducing the number of optical rounds. In particular, for the 64-GPU Binary Bruck configuration in Fig.~\ref{fig:reconfiguration-64}(a), once $R$ exceeds the reuse gap $d$, the optimal placement halves the rate at which completion time increases with reconfiguration time relative to the optimal direct-circuit schedule under contiguous placement, as follows from Lemma~\ref{lem:port-reuse} and~\eqref{eq:bruck-optimum}.

The physical reconfiguration time of an OCS does not necessarily translate into waiting during collective execution. In the 32-GPU experiments in Fig.~\ref{fig:reconfiguration-32}, TempoRank attains the transfer lower bound through $R=15$~ms for Recursive Doubling, ReduceScatter, and AllReduce, whereas SWOT attains this bound through $R=5$~ms, $2$~ms, and $2$~ms, respectively, among the sampled values. Together with the resource-saving results in Section~\ref{sec:implications}, these findings demonstrate that the temporal distribution of optical demands governs both the number of OCSs and the reconfiguration speed required to attain the transfer lower bound. Optimizing this distribution allows TempoRank to attain the transfer lower bound with fewer OCSs or slower optical reconfiguration.

\section{Related Work}
\label{sec:related}

\subsection{GPU Placement and Collective Design}

Prior work has reassigned MPI processes to reduce communication cost on a given network~\cite{Hoefler2011Topology}. RECCL~\cite{Zou2025RECCL} optimizes the assignment of collective participants over optical networks according to topology-dependent communication costs. TempoRank instead exploits the temporal distribution of optical demands: two placements with the same number of optical rounds can have different completion times because their local rounds occur at different positions.

Bruck~\cite{Bruck1997AllToAll} and Rabenseifner~\cite{Rabenseifner2004Reduction} describe classical collective algorithms whose communication structures are analyzed in this work. OptCCL~\cite{Shapley2026OptCCL} synthesizes collective algorithms for a given network, while Trivance~\cite{Juerss2026Trivance} reduces AllReduce rounds on multiport rings and tori. Our work retains the original sequence of communication rounds and optimizes GPU placement and optical scheduling.

\subsection{Optical Reconfiguration and Routing}

SWOT~\cite{Wu2026SWOT} optimizes communication and whole-OCS reconfiguration for a given sequence of required optical circuits. TempoRank changes that sequence through GPU placement: a local round can separate two uses of the same optical port. Harvest~\cite{Rahman2026Harvest} selects optical topology changes and multihop paths for a given traffic sequence. Bridge~\cite{Juerss2026Bridge} uses reusable subrings and multihop forwarding, whereas PCCL~\cite{Kumar2025PCCL} provisions direct circuits for collective demand. While Harvest and Bridge exploit existing circuits through multihop forwarding, TempoRank minimizes reconfiguration waiting while retaining direct optical transfers.

TopoOpt~\cite{Wang2023TopoOpt} jointly optimizes training parallelization and network topology; phase-aware OCS~\cite{Dong2026PhaseAware} amortizes reconfiguration across training phases in an NVSwitch/OCS system; and Flux~\cite{Troch2026Flux} schedules optical changes according to dependencies between computation and communication. These methods optimize optical reconfiguration across training phases or computation and communication tasks, whereas TempoRank optimizes GPU placement for the rounds of an individual collective.

\section{Discussion and Conclusion}
\label{sec:conclusion}

GPU placement determines not only which transfers cross servers but also how much time is available for optical reconfiguration between successive transfers. By analyzing optical port reuse, TempoRank establishes a general lower bound on reconfiguration waiting and characterizes when this waiting can be eliminated. The communication structure of each collective determines how its optical demands can be distributed over time. For the XOR patterns studied here, GPU placement allows the local rounds to be selected, whereas Binary Bruck imposes an unavoidable concentration of optical transfers. Exploiting these properties yields three globally optimal constructions that generate the complete GPU placement in linear time.

These results provide quantitative guidance for optical network design. Optimal GPU placement can reduce the number of required OCSs by up to 60\% in the representative configurations analyzed while attaining the transfer lower bound. Furthermore, for the studied collectives, whole-OCS reconfiguration attains the same optimal completion time as independent-port reconfiguration when their reconfiguration times are equal. Numerical evaluations demonstrate a speedup of up to $1.63\times$ over the fastest evaluated baseline.

\appendix
\renewcommand{\thesection}{\Alph{section}}
\section{Additional Numerical Results}
\label{app:additional-results}

\begin{figure*}[!t]
\centering
\includegraphics[width=0.96\textwidth]{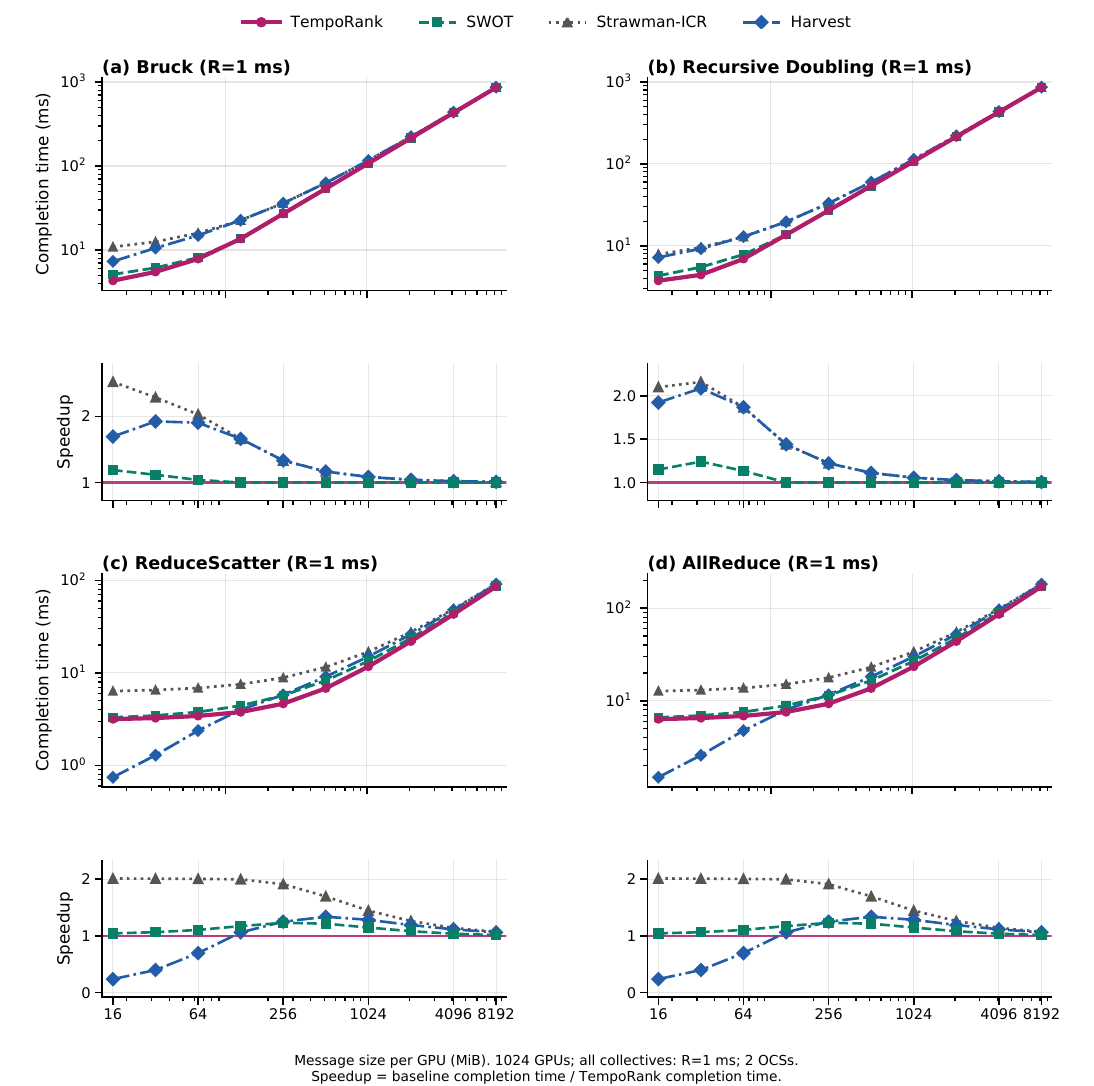}
\caption{Completion time and speedup across message sizes on 1024 GPUs. All four collectives use $R=1$~ms and two OCSs. The upper panels show completion time and the lower panels show speedup.}
\label{fig:message-1024}
\end{figure*}

\begin{figure*}[!t]
\centering
\includegraphics[width=0.96\textwidth]{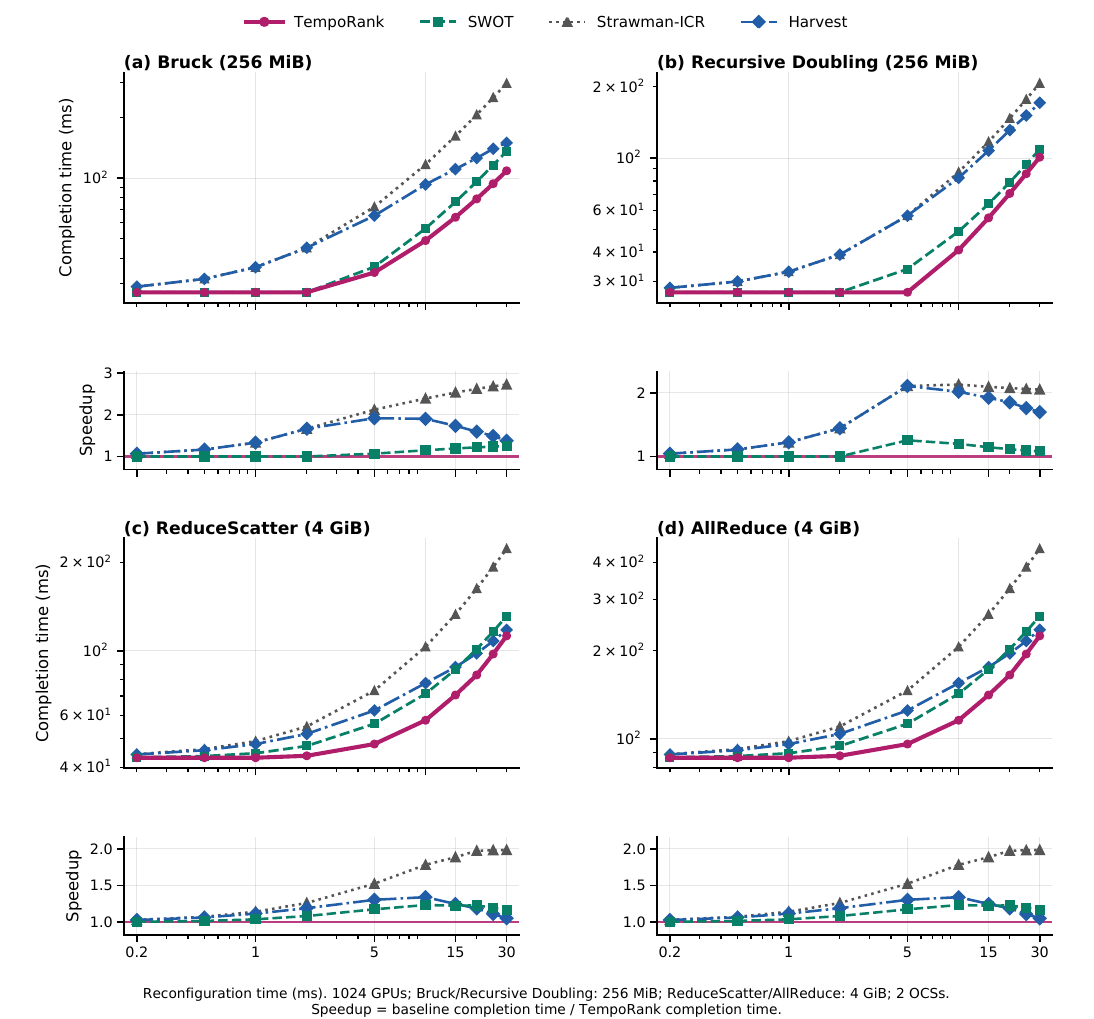}
\caption{Completion time and speedup across reconfiguration times on 1024 GPUs with two OCSs. Bruck and Recursive Doubling use 256~MiB/GPU; ReduceScatter and AllReduce use 4~GiB/GPU.}
\label{fig:reconfiguration-1024}
\end{figure*}

\begin{figure*}[!t]
\centering
\includegraphics[width=0.96\textwidth]{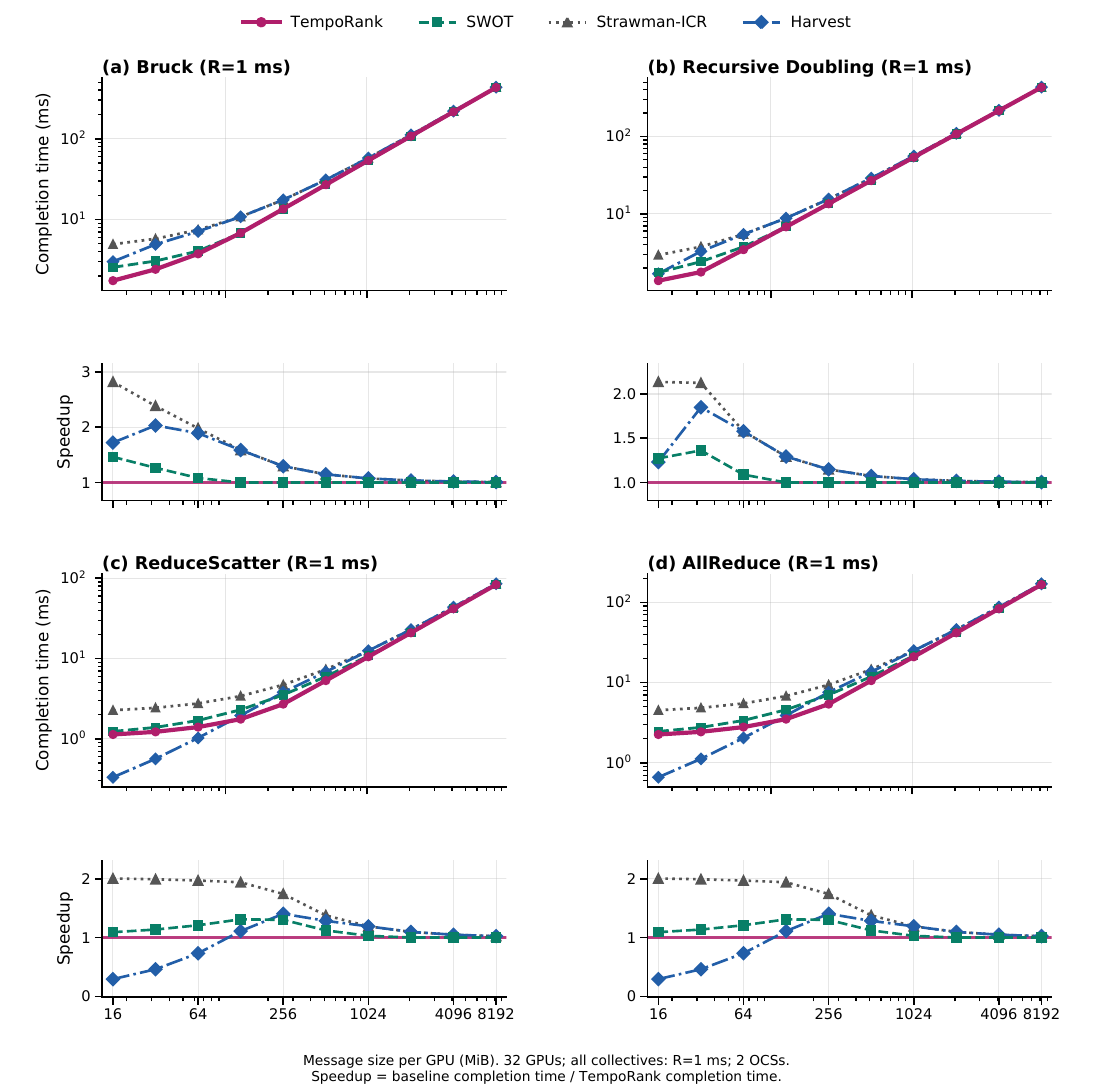}
\caption{Completion time and speedup across message sizes on 32 GPUs. All four collectives use $R=1$~ms and two OCSs.}
\label{fig:message-32}
\end{figure*}

\begin{figure*}[!t]
\centering
\includegraphics[width=0.96\textwidth]{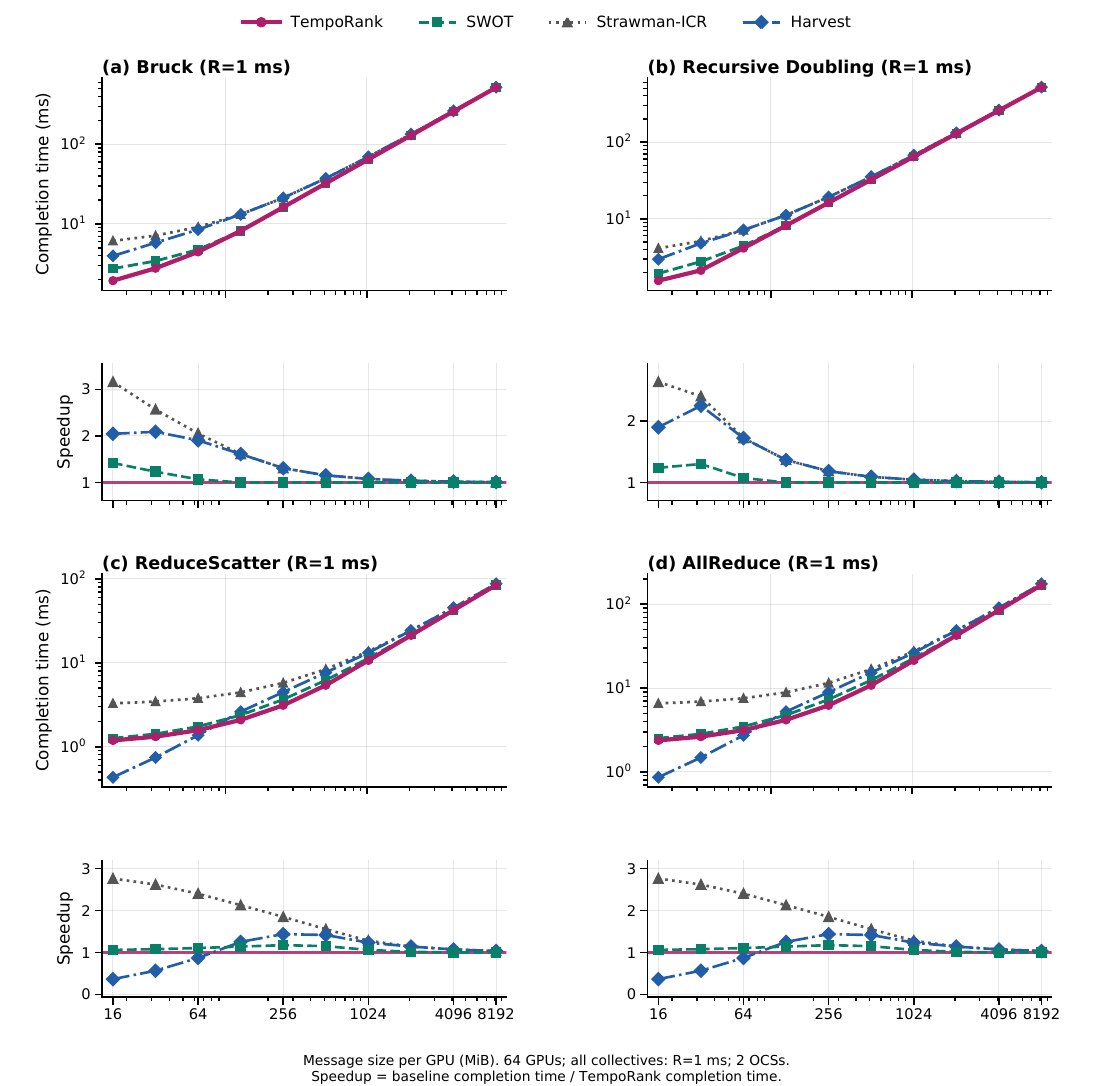}
\caption{Completion time and speedup across message sizes on 64 GPUs. All four collectives use $R=1$~ms and two OCSs.}
\label{fig:message-64}
\end{figure*}

\begin{figure*}[!t]
\centering
\includegraphics[width=0.96\textwidth]{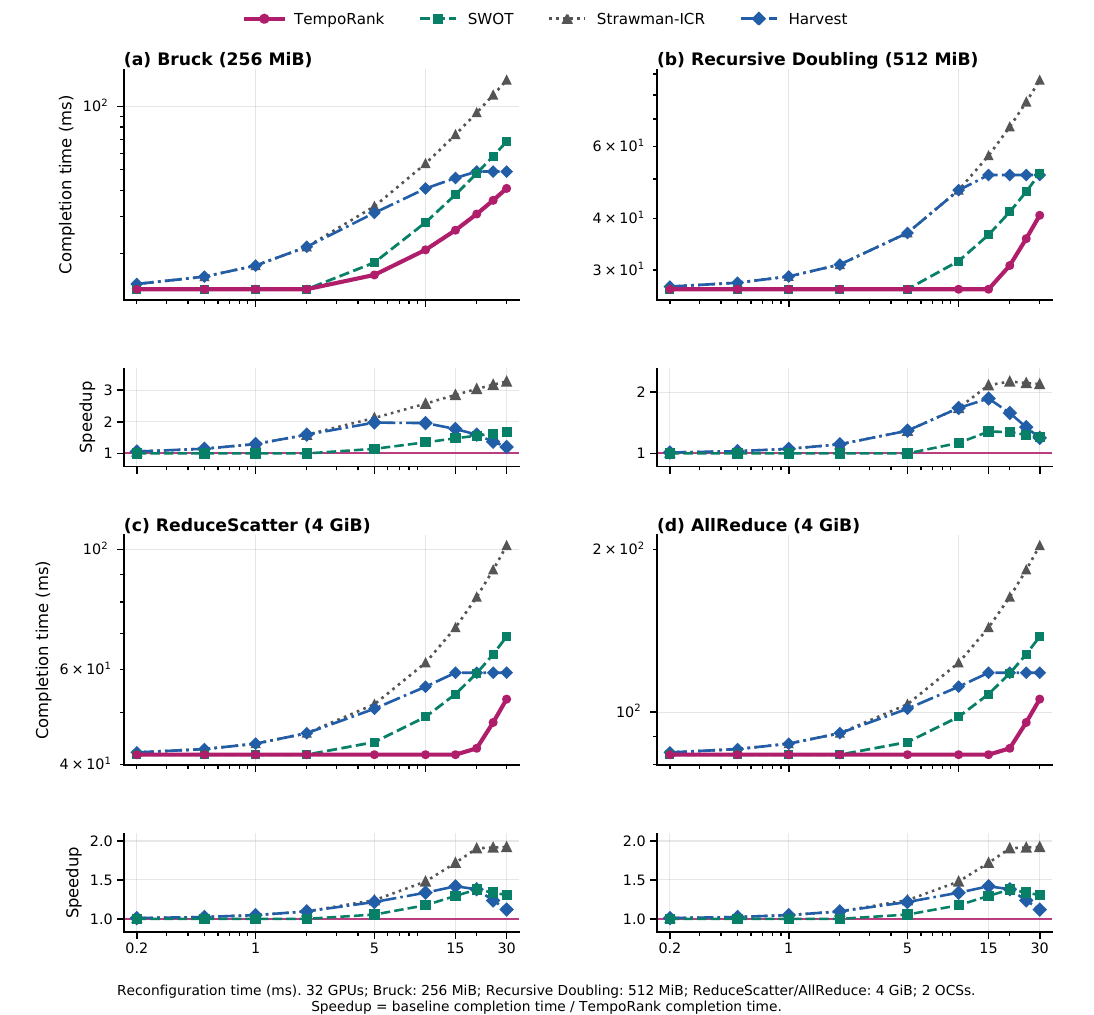}
\caption{Completion time and speedup across reconfiguration times on 32 GPUs. Message sizes are 256~MiB/GPU for Bruck, 512~MiB/GPU for Recursive Doubling, and 4~GiB/GPU for ReduceScatter and AllReduce. All collectives use two OCSs.}
\label{fig:reconfiguration-32}
\end{figure*}

\begin{figure*}[!t]
\centering
\includegraphics[width=0.96\textwidth]{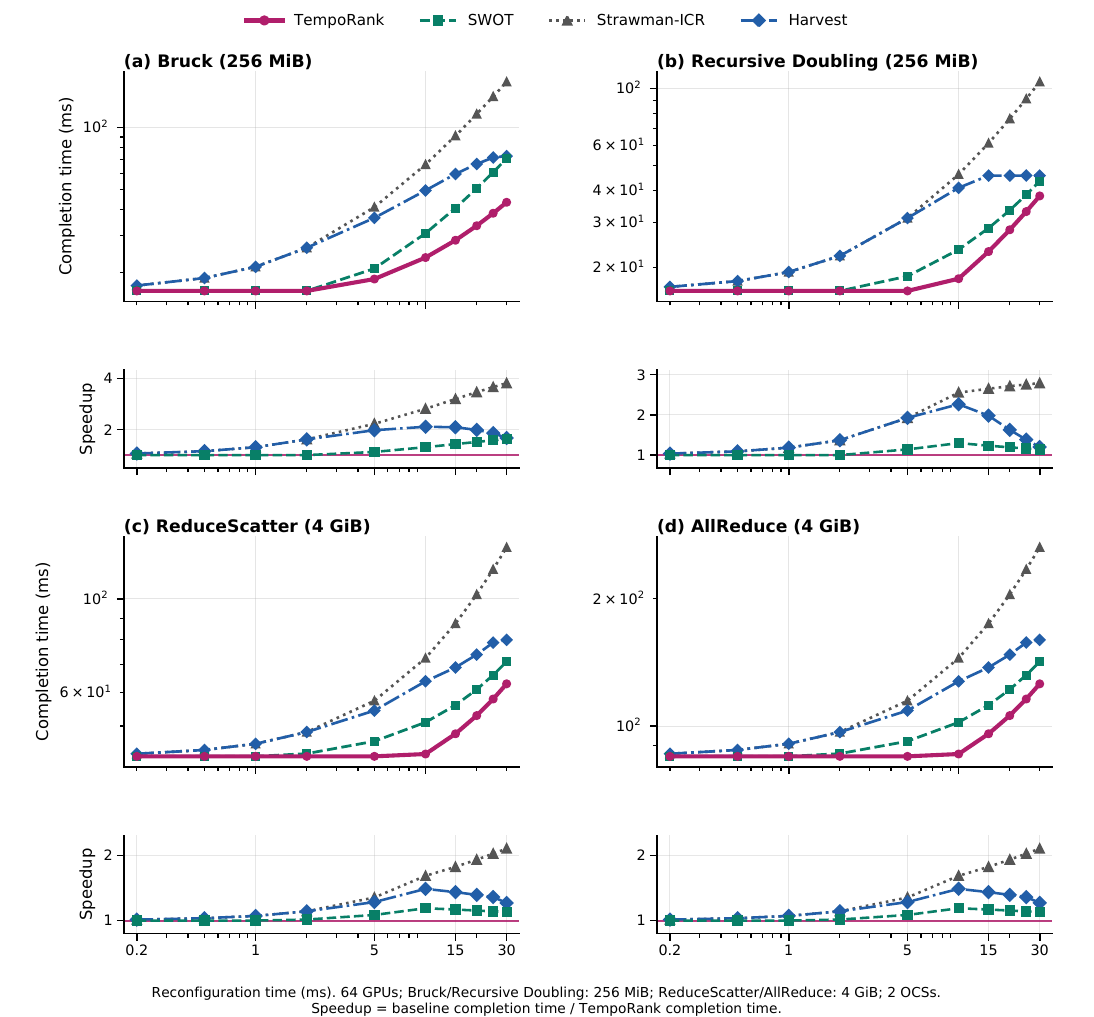}
\caption{Completion time and speedup across reconfiguration times on 64 GPUs. Bruck and Recursive Doubling use 256~MiB/GPU; ReduceScatter and AllReduce use 4~GiB/GPU. All collectives use two OCSs.}
\label{fig:reconfiguration-64}
\end{figure*}

Figures~\ref{fig:message-1024}--\ref{fig:reconfiguration-64} show completion time and speedup across message sizes and reconfiguration times on 32, 64, and 1024 GPUs. All systems use two OCSs, with the resource and initialization assumptions described in Section~\ref{sec:evaluation}.

\section{Optimality of the Placement Constructions}
\label{app:optimality}

By the exact reduction established in Section~\ref{sec:xor-locality}, optimizing GPU placement for single-stage XOR communication with arbitrary positive round durations is equivalent to selecting the $h$ local rounds. Applying Theorem~\ref{thm:placement-optimality} to the family of all increasing $q$-round sequences gives
\begin{equation}
T_{\mathrm{XOR}}^{\star}
=
G+\min_{\substack{
J\subseteq\{0,\ldots,k-1\}\\
|J|=h}}
\widehat W(\{0,\ldots,k-1\}\setminus J),
\label{eq:xor-reduction}
\end{equation}
where the recurrence in Proposition~\ref{prop:optimal-cyclic} is evaluated on the rounds in $\{0,\ldots,k-1\}\setminus J$ in increasing order.

For $q\leq N$, coordinate placement attains the transfer lower bound by assigning each optical round to a different OCS, proving the corresponding cases of Theorems~\ref{thm:rd} and~\ref{thm:rs-weighted}. In the remainder, assume $q>N$ and consider an arbitrary selection of $q$ rounds requiring optical transfers. The optical transfers at sequence positions $m,m+N,\ldots,q$ define $w$ successive reuse gaps whose intervening communication rounds do not overlap. Let $b_0,\ldots,b_w$ denote their round indices. Iterating Proposition~\ref{prop:optimal-cyclic} gives $\widehat W_q\geq\sum_{j=1}^{w}[R+\tau_{b_{j-1}+1}-\tau_{b_j}]^+$. These boundaries satisfy $b_0\geq m-1$, $b_w\leq k-1$, and $b_j-b_{j-1}\geq N$. Moving the first boundary to round $m-1$ and the last boundary to round $k-1$ can only increase the communication time within the corresponding reuse gaps. Hence, the minimum objective~\eqref{eq:rs-weighted-optimum} lower bounds the waiting of every placement.

Conversely, for any feasible boundaries, place $b_j-b_{j-1}-N$ consecutive local rounds before optical group $j$. These counts are nonnegative and sum to $k-m-wN=h$. The initial $m\leq N$ optical rounds incur no waiting because their OCSs are preconfigured, providing the base case for induction over the optical groups. Under nonincreasing round durations, the final reuse gap of each optical group leaves the most reconfiguration time uncovered. For an optical transfer with sequence index $t>N$ in complete optical group $j$, monotonicity gives $\widehat W_{t-N}\leq\widehat W_{m+(j-1)N}$, with equality when $t=m+jN$. By Proposition~\ref{prop:optimal-cyclic}, the cumulative waiting through any optical round in group $j$ is therefore at most $\widehat W_{m+(j-1)N}$ plus the largest value of $[R-g_t]^+$ in that group. Equality holds at its last optical round. Induction over the optical groups establishes attainment of the objective, which is minimized by the dynamic programming recurrence. Together with~\eqref{eq:xor-reduction}, this proves Theorem~\ref{thm:rs-weighted}.

For equal round durations $d$, the objective reduces to $\sum_{j=1}^{w}[R-(N-1+x_j)d]^+$ with $\sum_{j=1}^{w}x_j=h$. Its summands are nonincreasing and discretely convex in $x_j$. Hence, the exchange argument in Section~\ref{sec:recursive-doubling} establishes the optimality of the balanced distribution. Substituting the local-round counts selected by Algorithm~\ref{alg:rd} gives the expression in Theorem~\ref{thm:rd}.

Writing $b=m-1+jN+y$, with $0\leq y\leq h$, where $y$ counts the local rounds used so far, the transition constraint requires these counts to be nondecreasing. This establishes the state and predecessor bounds used in Section~\ref{sec:construction-complexity}. Storing traceback information, the dynamic programming values for two consecutive optical groups, and the round start times requires $\mathcal O(w(h+1)+k)$ space.

To implement coordinate placement in linear time, precompute two tables: one inserts the bits of each server index into positions outside $J$, and the other inserts the bits of each within-server GPU index into positions in $J$. The entry at index zero in each table is zero. Each remaining entry is obtained from the entry whose index has its lowest nonzero bit cleared, by inserting that bit at its corresponding position in the GPU index. We assume that basic bit operations, including locating the lowest nonzero bit of a machine word, take constant time. This takes constant word operations per entry and $\mathcal O(S+s+k)$ preprocessing time. Combining the two table entries by bitwise OR for each server index and within-server GPU index enumerates all $P=Ss$ distinct GPU indices, assigning exactly $s$ GPUs per server in $\mathcal O(P)$ additional word operations. Thus, explicit coordinate placement takes $\mathcal O(P)$ time in the adopted word-operation model.

For Recursive Doubling, assume $q\geq\max\{2h,2\}$ and equal round durations. If $N_{\min}=q$, the OCS count ratio is one. Otherwise, set $w=\lfloor(q-1)/N_{\min}\rfloor\geq1$. By~\eqref{eq:rd-optimum}, zero waiting requires $K\leq N_{\min}+\lfloor h/w\rfloor$, while contiguous GPU placement requires $N_{\mathrm{con}}=\min\{q,K\}$. Since $q\leq(w+1)N_{\min}\leq2wN_{\min}$, we have $wN_{\min}\geq\lceil q/2\rceil$, and hence $N_{\mathrm{con}}/N_{\min}\leq1+h/(wN_{\min})\leq1+h/\lceil q/2\rceil$. To attain this bound, choose $N=\lceil q/2\rceil$ OCSs and $R=(N+h-1)d$. For this choice of $N$, the construction in Section~\ref{sec:recursive-doubling} has $w=1$, so placing all $h$ local rounds before the complete optical group yields zero waiting. Also, $K=N+h\leq q$, giving $N_{\mathrm{con}}=N+h$. The established upper bound forces $N_{\min}=N$, proving attainment. The maximum fractional saving in the number of OCSs is therefore $h/(h+\lceil q/2\rceil)$.

For single-stage XOR communication, take an optimal local-round set $J$ and add the reservation intervals corresponding to its $h$ local rounds. Maximum overlap increases by at most $h$. Contiguous placement makes the first $h$ rounds local and therefore cannot require more OCSs than a pattern in which all rounds are optical. Hence, $N_{\mathrm{con}}\leq N_{\min}+h$. Now consider Rabenseifner ReduceScatter with $q\geq h+2$ and $d_i=d_0/2^i$. For $h=0$, every GPU occupies a separate server, and GPU placement cannot change the number of required OCSs. The maximum ratio is therefore one. For the nontrivial Rabenseifner resource-saving analysis below, we assume $h>0$. For $R>0$, a one-OCS zero-wait execution needs at least one local round between each pair of successive optical rounds. Since $h<q-1$, the exact reduction in~\eqref{eq:xor-reduction} rules out $N_{\min}=1$. Consequently, $N_{\mathrm{con}}/N_{\min}\leq1+h/2$. For $R=0$, both placements need only one OCS and the ratio is one.

To attain the Rabenseifner bound, use the coordinate placement with pattern $\mathrm O^q\mathrm L^h$ and choose
\[
\sum_{i=q-1}^{k-2}d_i
=d_{q-2}(1-2^{-h})<R\leq d_{q-2},
\]
where an empty sum is zero. This interval is nonempty. With two OCSs, every reuse gap in the initial $q$ optical rounds is at least $d_{q-2}$, so this placement has zero waiting. In contiguous GPU placement, the last $h+2$ optical rounds have indices $q-2,\ldots,k-1$. The sum of the durations strictly between the first and last of these rounds is less than $R$, so Lemma~\ref{lem:port-reuse} rules out $h+1$ OCSs. Combining this lower bound with $N_{\mathrm{con}}\leq N_{\min}+h$ gives $N_{\mathrm{con}}=h+2$ and $N_{\min}=2$. The exact maximum ratio is therefore $1+h/2$, and the maximum fractional saving in the number of OCSs is $h/(h+2)$. By the time-reversal argument in Section~\ref{sec:reducescatter}, the same OCS requirements apply to mirrored Rabenseifner AllReduce.

Dividing both bounds on $R$ by $d_{q-2}>0$ gives the condition in Table~\ref{tab:resource_savings}; equivalently, $R/d_0\in(4(1-2^{-h})2^{-q},4\cdot2^{-q}]$. More generally, for fixed $h>0$ and $q>h+2$, attaining the maximum ratio forces $N_{\min}=2$ and $N_{\mathrm{con}}=h+2$. Evaluating the last contiguous-placement reuse gaps for $h+1$ and $h+2$ OCSs then gives $(1-2^{-h})d_{q-2}<R\leq(2-2^{-h})d_{q-2}$. Thus, any maximizing reconfiguration time scales as $R=\Theta(d_{q-2})=\Theta(d_0s/P)$ in this regime.

For fixed $R>0$, $d_0$, and $h$, consider any fixed number of OCSs $N$. As $k=q+h$ increases, the final reuse gap under contiguous GPU placement is $\sum_{i=k-N}^{k-2}d_i\to0$. Proposition~\ref{prop:optimal-cyclic} therefore rules out zero waiting with any fixed $N$, so $N_{\mathrm{con}}\to\infty$. Since $0\leq N_{\mathrm{con}}-N_{\min}\leq h$, the fractional saving in the number of OCSs is at most $h/N_{\mathrm{con}}\to0$.

For the Binary Bruck OCS count ratio in Table~\ref{tab:resource_savings}, assume $q>0$ and equal round durations $d$. Under contiguous GPU placement, GPU $s-1$ requires an optical transfer in every round: offsets smaller than $s$ cross into the next server, and larger offsets change the server index. By Lemma~\ref{lem:port-reuse}, serving these $k$ consecutive optical transfers without waiting requires at least $\min\{k,K\}$ OCSs. This bound is attainable by assigning successive communication rounds cyclically to these OCSs, each configured for the corresponding complete GPU permutation, even if only a subset of its circuits is used. Any reused OCS has at least $(K-1)d\geq R$ time to reconfigure between rounds. Equation~\eqref{eq:bruck-optimum} gives $\min\{q,K\}$ OCSs for the Binary Bruck construction. Their ratio is one for $K\leq q$, equals $K/q$ for $q<K<k$, and reaches its maximum $k/q=1+h/q$ for $K\geq k$, equivalently $R/d>k-2$. Thus, the maximum fractional saving in the number of OCSs is $h/k$.

For fixed $h$, the Recursive Doubling and Bruck fractional savings in the number of OCSs tend to zero as $q$ increases, while the Rabenseifner value remains $h/(h+2)$. When $P=s^3$, we have $q=2h$, and $h\geq2$ ensures that the conditions in Table~\ref{tab:resource_savings} are satisfied. The maximum fractional savings in the number of OCSs are then $1/2$ for Recursive Doubling, $h/(h+2)$ for Rabenseifner, and $1/3$ for Binary Bruck, with the Rabenseifner saving tending to one as $h$ increases. These are maxima over reconfiguration time, which may vary with the cluster and server sizes.

\begingroup
\small

\endgroup
\end{document}